\documentclass{IEEEtran}
\ifdefined\pdfoutput\pdfoutput=1\fi
\usepackage[T1]{fontenc}
\usepackage{cite}
\usepackage{amsmath,amssymb,amsfonts}
\usepackage{graphicx}
\usepackage{textcomp,nicefrac}
\begin{document}

\title{High Energy Resolution and Fast Timing Associated Particle Imaging with HPGe Detectors}

\author{Mauricio Ayllon Unzueta, Jon C. Batchelder, Emanuel V. Chimanski, Juan Cristhian Luque Gutierrez, John O. Goldsten, Arun Persaud, Jack T. Wilson, C. Joseph Henderson, Lee A. Bernstein, Julius Meyer, and Patrick N. Peplowski
\thanks{This work has been submitted to the IEEE for possible publication. Copyright may be transferred without notice, after which this version may no longer be accessible.}
\thanks{The information, data, or work presented herein was funded by the US Department of Energy, Office of Science, Office of Nuclear Physics, within the Nuclear Data Interagency Working Group (NDIAWG) Research Program. The work at Lawrence Berkeley National Laboratory was performed under Contract No. DE-AC02-05CH11231. The work at Brookhaven National Laboratory was sponsored by the Office of Nuclear Physics, Office of Science of the U.S. Department of Energy under Contract No. DE-SC0012704 with Brookhaven Science Associates, LLC. The work performed by the Johns Hopkins Applied Physics Laboratory was performed under contract DE-SC0024561.}
\thanks{M. Ayllon Unzueta and A. Persaud are with Lawrence Berkeley National Laboratory, 1 Cyclotron Road, Berkeley, CA 94720 USA (e-mail: mayllonu@lbl.gov).}
\thanks{E. V. Chimanski is with the National Nuclear Data Center, Brookhaven National Laboratory, 98 Rochester St, Upton, NY 11973 USA.}
\thanks{J. C. Luque Gutierrez is with Lawrence Berkeley National Laboratory, 1 Cyclotron Road, Berkeley, CA 94720 USA, and also with North Carolina State University, 2500 Stinson Drive, Raleigh, NC 27695 USA.}
\thanks{J. O. Goldsten, J. T. Wilson, and P. N. Peplowski are with The Johns Hopkins Applied Physics Laboratory, 11101 Johns Hopkins Road, Laurel, MD 20723 USA.}
\thanks{L. A. Bernstein, J. C. Batchelder, and C. J. Henderson are with Lawrence Berkeley National Laboratory, 1 Cyclotron Road, Berkeley, CA 94720 USA, and also with the University of California Berkeley, 110 Sproul Hall, Berkeley, CA 94720 USA.}
\thanks{J. Meyer is with TU Darmstadt, Karolinenplatz 5, 64289 Darmstadt, Germany.}}

\maketitle

\begin{abstract}
Deuterium--tritium associated particle imaging uses the nearly back-to-back emission of an $\alpha$-particle and a 14.1-MeV neutron to tag the neutron's emission time and direction. Coincidence measurements of prompt $\gamma$-rays can then provide three-dimensional, spatially resolved elemental information. Conventional associated particle imaging systems use fast scintillators for $\alpha$-particle and $\gamma$-ray detection, achieving time-of-flight resolutions of approximately 1~ns, but their $\gamma$-ray energy resolution limits the separation of closely spaced spectral lines in some applications. For example, LaBr\textsubscript{3}(Ce) provides approximately 3\% energy resolution at 662~keV, compared with approximately 0.3\% for high-purity germanium. Cylindrical coaxial germanium detectors have traditionally offered poorer timing resolution, typically 4--10~ns after optimization with \textsuperscript{60}Co sources (1173 and 1332~keV) and 17~ns or more in reported associated particle imaging systems, limiting their use for background suppression and/or depth-resolved imaging. We demonstrate an associated particle imaging system incorporating a high-purity germanium detector with a timing resolution of 3.5~ns full width at half maximum at 1312~keV. This performance was obtained using digital constant-fraction discrimination with offline optimization of the timing parameters, supported by careful control of electronic noise. The result narrows the timing gap between germanium detectors and scintillators while retaining the substantially better energy resolution of germanium. Combining nanosecond-scale timing with high-resolution $\gamma$-ray spectroscopy could improve elemental identification and reduce spectral interference in applications including prompt $\gamma$-ray cross-section measurements, security screening, mineral assay, and planetary exploration.
\end{abstract}

\begin{IEEEkeywords}
Associated particle imaging, constant fraction discrimination, high-purity germanium detectors, neutron time-of-flight, timing resolution.
\end{IEEEkeywords}

\section{Introduction}
\label{sec:introduction}

\IEEEPARstart{H}{igh-purity} germanium (HPGe) detectors offer unmatched energy resolution among $\gamma$-ray detector technologies (typically 0.2--0.3\% at 662~keV) making them the preferred choice wherever precise identification of closely spaced $\gamma$-ray lines is required. However, their timing performance ($\sim$4--10~ns) lags far behind fast scintillator detectors, and achieving sub-10~ns coincidence time resolution with large-volume coaxial HPGe detectors remains a significant instrumentation challenge, with values, after optimization, ranging from 4--10~ns, mostly measured with \textsuperscript{60}Co sources (1173 and 1332~keV) \cite{knoll,mihailescu,crespi,cooper}.

The fundamental difficulty lies in the charge collection process. Unlike scintillator detectors, where timing is derived from a fast optical pulse, HPGe detectors produce an electrical signal through the drift of electron--hole pairs generated by the $\gamma$-ray interaction. The drift time, and therefore the shape of the preamplifier pulse, depends strongly on the interaction position within the crystal; for example, the early part of the rise is generally faster near the central contact than near the outer surface \cite{knoll,abt}. Typical collection times range from tens to hundreds of nanoseconds depending on crystal geometry and bias voltage. This position-dependent pulse shape variation is the fundamental obstacle to precise timing, as it introduces a spread in measured coincidence times that no time-pickoff algorithm can fully eliminate. Electronic noise adds a further timing jitter, which decreases with increasing signal amplitude and can be reduced by careful design of the detector chain.

The choice of time-pickoff method nevertheless has a significant impact on the achievable resolution. Constant fraction discrimination (CFD) removes the amplitude-dependent walk of a fixed-threshold discriminator (Section~\ref{sec:cfd}), but residual pulse shape variation in HPGe means that CFD alone cannot eliminate the time spread, and the resolution remains sensitive to the choice of CFD parameters. Crespi et al. \cite{crespi} showed that pulse shape analysis (PSA), in which each HPGe signal is compared with a set of reference pulse shapes, improves the resolution from 7.6~ns with an optimized standard CFD to 3--4~ns for \textsuperscript{60}Co $\gamma$-rays measured against a LaCl\textsubscript{3}(Ce) scintillator, though at the cost of significantly greater algorithmic complexity. Cooper and Koltick \cite{cooper} reported a timing resolution of $\sigma < 2$ ns (FWHM $<$ 4.7~ns) at count rates up to 40~kHz for a 50\% relative efficiency coaxial HPGe detector, measured against a NaI(Tl) scintillator with a \textsuperscript{60}Co source and analog CFD timing. Although motivated by API, that work did not report $\alpha$--$\gamma$ timing measurements with tagged neutrons. Digital processing of HPGe preamplifier signals has since become standard.

In Associated Particle Imaging (API), where the coincidence occurs between an HPGe $\gamma$-ray detector and a fast $\alpha$-particle detector, few comparable measurements have been published. Bucher et al. \cite{bucher2022} demonstrated an HPGe-based API system for detection of chemical warfare agents and explosives but explicitly noted that their timing performance was inferior to that of scintillator-based API systems \cite{sardet}. Based on their published coincidence spectra \cite{bucher2023}, the resolution of that system is estimated to be on the order of 20--30~ns for $\gamma$-ray energies above approximately 1~MeV. Similarly, the TANGRA collaboration estimated an HPGe time resolution of 26~ns for $\gamma$-ray energies of 600--900~keV, improving to 17~ns at 3600--3900~keV, in measurements with tagged 14.1-MeV neutrons \cite{grozdanov}.

In this work, we present a deuterium--tritium (DT) API system coupled to an HPGe detector achieving a time-of-flight (TOF) resolution of 3.5~ns full width at half maximum (FWHM) at 1312~keV between the HPGe and a cerium-doped yttrium aluminum perovskite (YAP(Ce)) $\alpha$-particle detector, accomplished through digital CFD timing with offline optimization of the CFD parameters, supported by careful noise control in the detector chain. For a 14.1-MeV neutron, 3.5~ns corresponds to a depth resolution of approximately 18~cm and represents, to the best of our knowledge, the best timing performance reported for an HPGe-based API system. The remainder of this paper is organized as follows: Section~\ref{sec:na22} describes a \textsuperscript{22}Na coincidence experiment, the CFD algorithm details, and the CFD optimization procedure; Section~\ref{sec:api} presents the API technique, the experimental setup, the measured TOF resolution, and its energy dependence; Section~\ref{sec:discussion} discusses noise mitigation in the HPGe detector chain and radiation tolerance; and Section~\ref{sec:conclusions} presents the conclusions and outlook.

\section{\textsuperscript{22}Na Coincidence Experiment}
\label{sec:na22}

\subsection{Experimental Setup}
\label{sec:na22setup}

\begin{figure}[!t]
\centering
\includegraphics[width=\columnwidth]{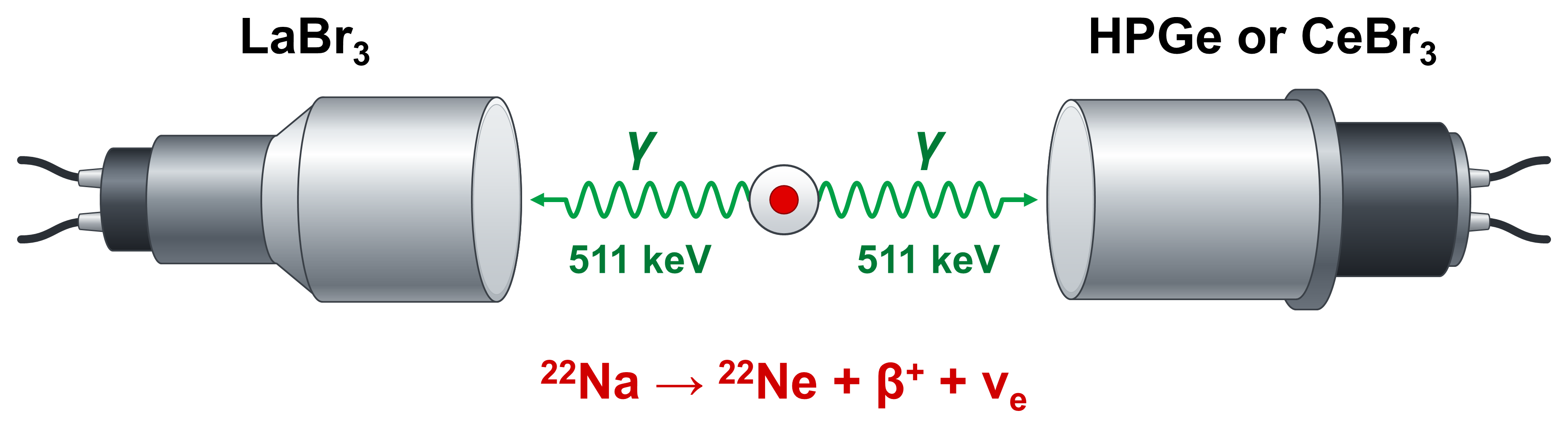}
\caption{Experimental setup used for optimization of timing parameters showing a \textsuperscript{22}Na decay event and two $\gamma$-ray detectors placed facing each other.}
\label{fig:na22setup}
\end{figure}

Optimizing the timing performance of a two-detector system can be studied independently of the full API setup using the experimental arrangement shown in Fig.~\ref{fig:na22setup}.

A \textsuperscript{22}Na radioactive source is placed midway between two $\gamma$-ray detectors, which are oriented on opposite sides of the source, facing each other. \textsuperscript{22}Na decays by $\beta$\textsuperscript{+} emission, as follows: \textsuperscript{22}Na $\rightarrow$ \textsuperscript{22}Ne + $\beta$\textsuperscript{+} + $\nu$\textsubscript{e}, and the emitted positron annihilates promptly with a surrounding electron, producing two 511-keV $\gamma$-rays emitted simultaneously in opposite directions. As a consequence, the two $\gamma$-ray detectors are capable of detecting the paired 511-keV $\gamma$-rays in coincidence. The distribution of measured time differences between the coincident $\gamma$-rays in the two detectors directly characterizes the TOF resolution of the system at 511~keV, making this a convenient and well-controlled benchmark.

The $\gamma$-ray detection suite consisted of three detectors: a 76.2-mm (3-in) LaBr\textsubscript{3}(Ce) scintillator (Saint-Gobain; hereafter LaBr\textsubscript{3}) biased at $-$750~V, a 50.8-mm (2-in) CeBr\textsubscript{3} scintillator (Scionix) biased at $-$780~V (used only for the \textsuperscript{22}Na experiment), and an ORTEC coaxial n-type HPGe detector biased at $-$4800~V (crystal length of 68.4~mm and diameter of 73.9~mm) \cite{peplowski_atlas}. Waveforms from all detectors were digitized at 500 MHz and recorded using a PIXIE-16 (XIA) data acquisition system (DAQ).

\subsection{Constant Fraction Discrimination Timing}
\label{sec:cfd}

The time resolution achievable in any such system depends primarily on three signal characteristics: the rise time of the detector pulse, the stability of the detector baseline signal (the noise floor), and the signal amplitude above the noise floor. Extracting a precise timestamp from a detector pulse is a non-trivial task when pulse amplitudes vary from event to event, as is the case in any radiation detector operating across a range of deposited energies (dynamic range). A leading-edge discriminator introduces timing walk under these conditions, since pulses of different amplitudes cross the threshold at different times even when the underlying interactions are simultaneous.

CFD mitigates timing walk by defining the trigger point as a fixed fraction of each pulse's own amplitude, rather than a fixed absolute voltage. In its simplest digital implementation, the CFD timestamp is derived from the zero crossing of a signal formed by subtracting a delayed copy of the pulse from an attenuated version of it, as expressed in \eqref{eq:cfd}:
\begin{equation}
\mathrm{CFD}(t) = \omega\, a(t) - a(t-D)
\label{eq:cfd}
\end{equation}
where $a(t)$ is the baseline-subtracted digitized pulse waveform, $D$ is the delay in samples (one sample corresponds to 2~ns at the 500-MHz sampling rate, so that $D = 28$ is a delay of 56~ns; this convention is used throughout the paper), and $\omega$ is the constant fraction (attenuation) parameter, with $0 < \omega < 1$. The zero crossing of CFD$(t)$ provides the timestamp. The two free parameters $D$ and $\omega$ govern the shape of the composite signal and therefore the timing precision; their optimal values depend on the pulse shape characteristics of the specific detector. These parameters can be determined and optimized empirically using the \textsuperscript{22}Na coincidence setup described above, by minimizing the width of the measured time-difference distribution as a function of $D$ and $\omega$.

\subsection{CFD Parameter Optimization With a \textsuperscript{22}Na Source}
\label{sec:cfdopt}

CFD parameter optimization was carried out using the \textsuperscript{22}Na coincidence setup described in Section~\ref{sec:na22setup} and shown in Fig.~\ref{fig:na22setup}. Waveforms from all detectors were captured and stored in memory for offline post-processing, allowing the HPGe CFD parameters to be optimized independently for subsequent API experiments. In the offline analysis, the baseline of each waveform was estimated from the pre-trigger samples and subtracted, and the HPGe waveforms were smoothed with an 8-sample (16-ns) moving average. The resolution is insensitive to this smoothing window length: varying it between 8 and 24~ns changes the FWHM by no more than 0.2~ns at 511~keV, within the measurement uncertainties. The smoothing reduces baseline noise and improves the FWHM by approximately 0.5~ns compared with unsmoothed waveforms. Because it is applied identically to all pulses, its delay is common to all events and does not broaden the timing distribution. The timestamp was obtained by linear interpolation between the two samples bracketing the CFD zero crossing that follows the first excursion of the CFD signal above a threshold; events without a valid zero crossing were rejected. Replacing the two-point interpolation with a linear or quadratic fit to two or three samples on each side of the zero crossing did not significantly change the FWHM of the smoothed waveforms, indicating that the smoothing already suppresses the sample-to-sample noise. Without smoothing, however, a linear fit to three samples on each side improves the FWHM at 511~keV by approximately 0.4~ns, similar to the gain from smoothing, although approximately 2\% of the events are rejected in that case. Because this fit uses only six samples per event, it may be an attractive alternative to continuous smoothing for real-time implementation on a field-programmable gate array (FPGA).

\begin{figure}[!t]
\centering
\includegraphics[width=\columnwidth]{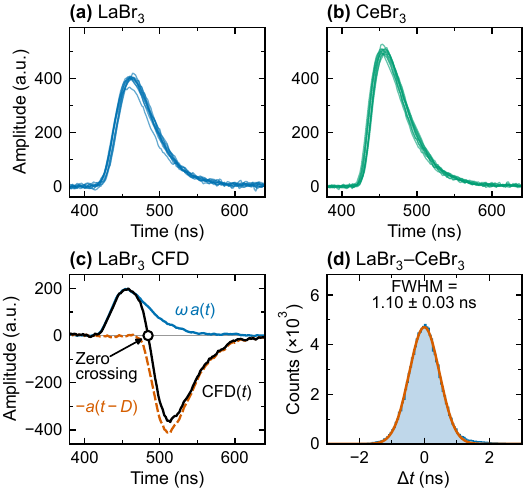}
\caption{Sample detector traces for (a) LaBr\textsubscript{3} and (b) CeBr\textsubscript{3} for 511-keV events, (c) details of the CFD implementation for a LaBr\textsubscript{3} trace ($D = 28$, $\omega = 0.48$), and (d) the resulting LaBr\textsubscript{3}--CeBr\textsubscript{3} time-difference distribution.}
\label{fig:labrcebr}
\end{figure}

As a baseline validation of the CFD implementation, a timing measurement was first performed between the LaBr\textsubscript{3} and CeBr\textsubscript{3} detectors. Both are fast scintillators with comparable pulse shapes and an expected coincidence time resolution on the order of 1~ns, making them a natural benchmark. Figs.~\ref{fig:labrcebr}(a) and \ref{fig:labrcebr}(b) show representative raw traces from both detectors corresponding to the 511-keV annihilation peak from the \textsuperscript{22}Na decay, and Fig.~\ref{fig:labrcebr}(c) illustrates the details of the CFD algorithm as applied to a representative LaBr\textsubscript{3} trace. The CFD response is nearly identical for CeBr\textsubscript{3} owing to the similar rise and decay times of both scintillators. The resulting time-difference distribution, shown in Fig.~\ref{fig:labrcebr}(d), yields a FWHM of 1.10~$\pm$~0.03~ns with optimized parameters $D = 28$ (56~ns) and $\omega = 0.48$ applied to both detectors, consistent with expectations. The uncertainty reflects the variation of the fitted FWHM when the Gaussian fit window is varied between $\pm1.5\sigma$ and $\pm3\sigma$, which captures the effect of small non-Gaussian tails in the distribution.

\begin{figure}[!t]
\centering
\includegraphics[width=\columnwidth]{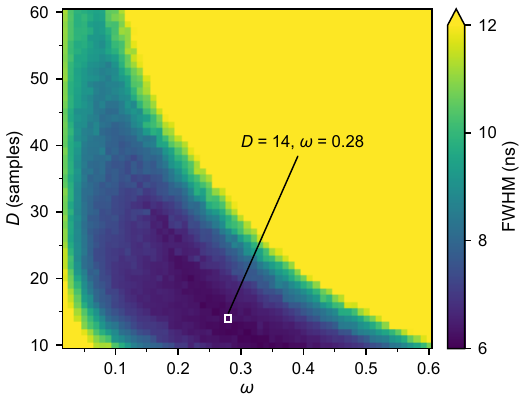}
\caption{Grid optimization results obtained by varying the CFD parameters $D$ and $\omega$ in the HPGe traces. The square marks the selected parameters, which give a FWHM of 5.8~ns with the central fit of Fig.~\ref{fig:labrhpge}.}
\label{fig:optimization}
\end{figure}

The CeBr\textsubscript{3} detector was then replaced with the HPGe in the same setup, and the experiment with a \textsuperscript{22}Na source was repeated for the LaBr\textsubscript{3}--HPGe pair. Energy gating around the 511-keV peak was applied as before. For the optimal HPGe parameters, 19 of the 22,267 events in the energy gates (0.09\%) were rejected because no valid zero crossing was found. The LaBr\textsubscript{3} parameters were set to ($D = 28$, $\omega = 0.48$), as optimized in the LaBr\textsubscript{3}--CeBr\textsubscript{3} measurement, and only the HPGe parameters were varied. A grid search optimization procedure over $D$ and $\omega$ was performed, with results shown in Fig.~\ref{fig:optimization}. The grid resolution is 0.01 for $\omega$ and 1 for D.

\begin{figure}[!t]
\centering
\includegraphics[width=\columnwidth]{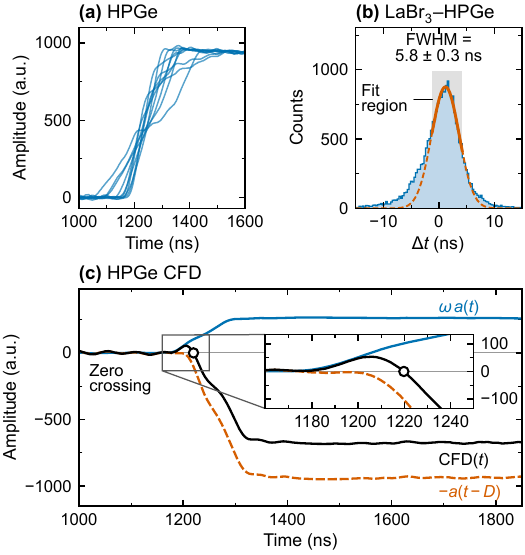}
\caption{(a) Sample HPGe traces corresponding to the 511-keV annihilation peak of \textsuperscript{22}Na, (b) time-difference spectrum between LaBr\textsubscript{3} and HPGe with the central Gaussian fit, and (c) an example CFD calculation with $D = 14$, $\omega = 0.28$.}
\label{fig:labrhpge}
\end{figure}

The optimization landscape reveals a well-defined, stable valley of sub-10~ns time resolution, indicating that the optimal region is robust to small parameter variations. We therefore selected $(D, \omega)$ near the center of the valley, with a relatively high value of $\omega$ to limit the sensitivity to baseline noise (see below). The selected parameters and resulting time resolutions are summarized in Table~\ref{tab:cfd}. We found that $D$ for HPGe is about half the value of LaBr\textsubscript{3}. Using these values, a FWHM of 5.8~$\pm$~0.3~ns was obtained for the LaBr\textsubscript{3}--HPGe coincidence at 511~keV, as shown in Fig.~\ref{fig:labrhpge}. The optimal HPGe parameters are insensitive to the choice of the LaBr\textsubscript{3} parameters.

\begin{table}[!t]
\caption{Optimized CFD Parameters for HPGe at 511~keV Given Fixed Parameters for LaBr\textsubscript{3}}
\label{tab:cfd}
\centering
\begin{tabular}{lccc}
\hline
Detector & $D$ & $\omega$ & FWHM (ns)\\
\hline
LaBr\textsubscript{3} & 28 & 0.48 & \\
HPGe & 14 & 0.28 & \raisebox{1.4ex}[0pt]{5.8~$\pm$~0.3}\\
\hline
\end{tabular}
\end{table}

As observed in Fig.~\ref{fig:labrhpge}(c), the CFD trace before the zero crossing approaches the noise floor for low values of $\omega$, which sets a lower limit on $\omega$. This effect contributes to the non-Gaussian tails of the distribution in Fig.~\ref{fig:labrhpge}(b), which are more pronounced on the early side (6\% of the events lie more than 3$\sigma$ below the peak, compared with 2\% above it) and are reduced with either higher $\omega$ values or higher-energy $\gamma$-rays. Therefore, the FWHM was obtained from a Gaussian fit to the central region of the peak, using only bins above half of the maximum within $\pm$3~ns of the peak (approximately $\pm1.2\sigma$). The quoted uncertainty is half the spread of the FWHM values obtained with fit windows of $\pm$2~ns, $\pm$2.5~ns, and the full range; the statistical uncertainty of the central fit is 0.16~ns. The FWHM read directly from the histogram is approximately 6~ns, consistent with the fitted value, whereas the full width at tenth maximum is 13--14~ns, compared with 10.7~ns for a Gaussian of the same FWHM. Approximately 62\% of the events lie within $\pm$FWHM/2 of the peak, compared with 76\% for a Gaussian. The tails therefore place a fraction of the events outside a TOF window matched to the FWHM, which should be considered when selecting time gates in API measurements. Note that the timing reconstruction occurs independently of the energy reconstruction in our digital DAQ, and thus the parameters used for timing do not impact the energy resolution performance of the system.

\section{API Experiment}
\label{sec:api}

\subsection{Associated Particle Imaging}
\label{sec:apitechnique}

The DT fusion reaction, shown in \eqref{eq:dt}, provides the physical basis of the API technique. In a compact DT neutron generator, a focused beam of deuterium and tritium ions is accelerated onto a titanium target, where the implanted ions accumulate and undergo fusion with subsequent DT ions. Each reaction produces a 14.1-MeV neutron and a 3.5-MeV $\alpha$-particle, emitted back-to-back in the center-of-mass frame, as a direct consequence of momentum conservation.
\begin{equation}
\mathrm{D} + \mathrm{T} \rightarrow \mathrm{n}\,(14.1~\mathrm{MeV}) + \alpha\,(3.5~\mathrm{MeV})
\label{eq:dt}
\end{equation}

\begin{figure}[!t]
\centering
\includegraphics[width=\columnwidth]{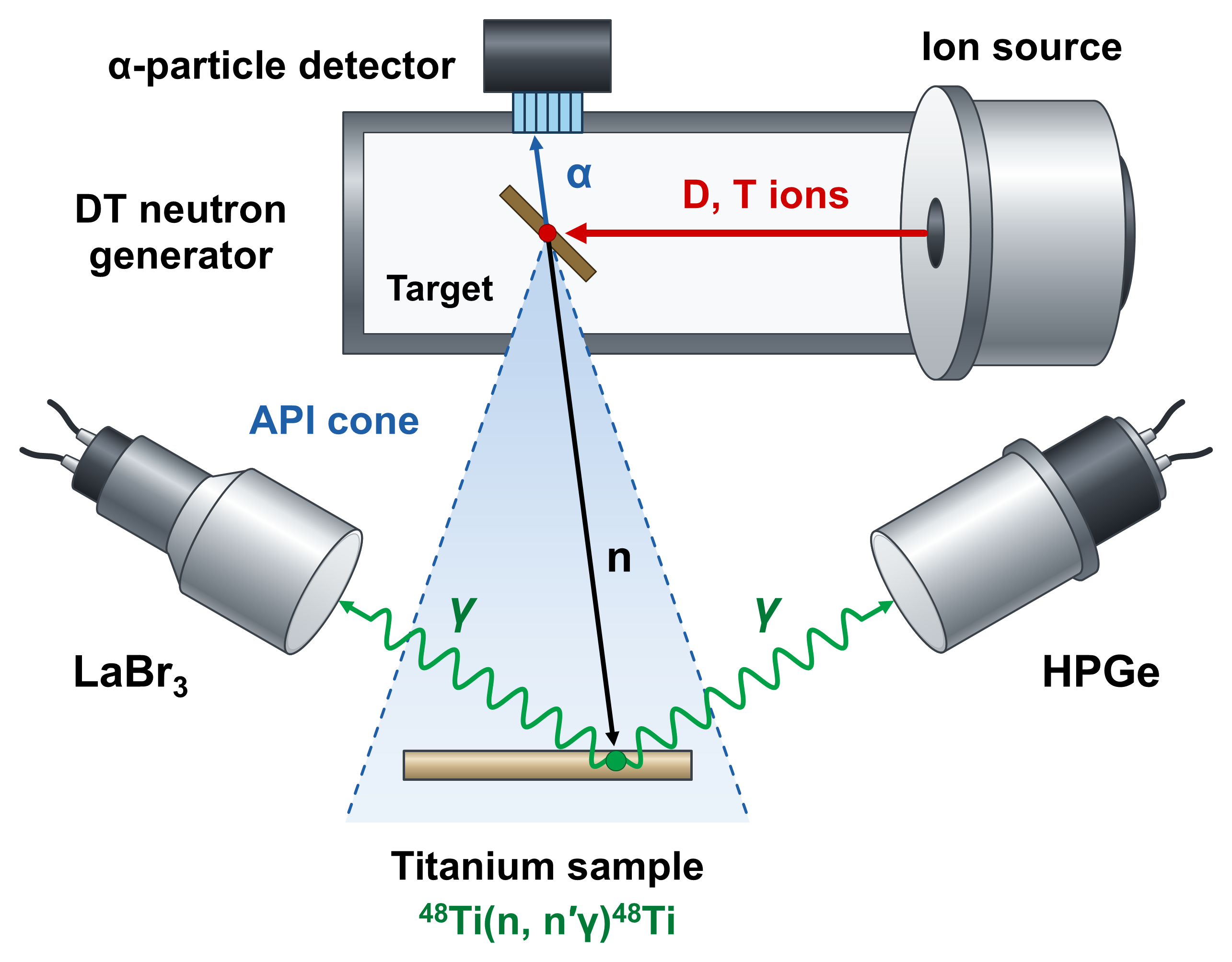}
\caption{Schematic of an API system showing a tagged neutron inducing prompt $\gamma$-ray emission in a thin titanium sample.}
\label{fig:apischematic}
\end{figure}

The back-to-back kinematics of the DT reaction make individual neutron tagging possible via detection of the corresponding $\alpha$-particle. By embedding a position-sensitive $\alpha$-particle detector within the neutron generator and maintaining a small, well-defined beam spot on the target, the detected position of each $\alpha$-particle uniquely determines the emission direction of its associated neutron. The $\alpha$-particle arrival time simultaneously establishes the precise moment of the DT reaction, providing the neutron start time. Together, these two quantities define the full 3D velocity vector of each tagged neutron on an event-by-event basis, as illustrated in Fig.~\ref{fig:apischematic}.

The API detector geometry defines a spatial range within which neutron tagging is possible. This region is called the API cone (Fig.~\ref{fig:apischematic}). The sample of interest for interrogation is placed within the API cone, where it is exposed to the tagged neutrons when the DT generator is active. When a tagged neutron interacts with the interrogated sample, whether through scattering or $\gamma$-producing reactions, coincident detection of the $\alpha$-particle and the resulting secondary radiation enables a TOF measurement. The 3D coordinates of each interaction vertex are then reconstructed from the neutron direction vector and the measured flight time, yielding spatially resolved elemental composition information. The XY coordinates are determined from the $\alpha$-particle position. The depth (Z) resolution of the reconstructed image is set by the TOF resolution between the $\alpha$-particle signal in the YAP(Ce) scintillator and the $\gamma$-ray signal in the $\gamma$-ray detector. Previous work demonstrated a time resolution of approximately 1.25~ns from the measured depth resolution for 4.4-MeV $\gamma$-rays in this API system with LaBr\textsubscript{3} \cite{ayllon_rsi}. For a 14.1-MeV neutron, 1~ns corresponds to a Z position uncertainty of $\sim$5~cm.

\subsection{API Setup}
\label{sec:apisetup}

\begin{figure}[!t]
\centering
\includegraphics[width=2.8in]{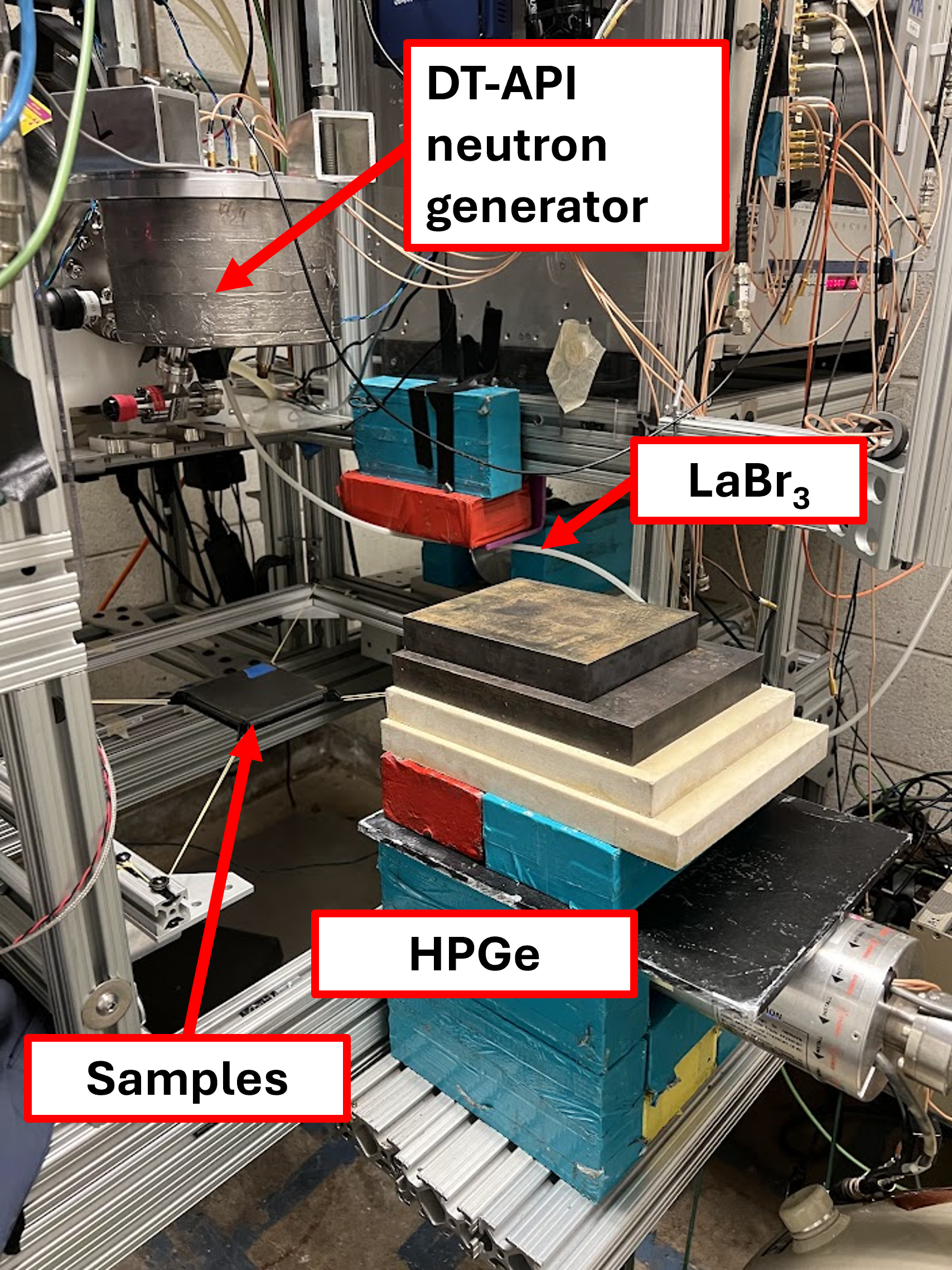}
\caption{API setup showing the placement of detectors and samples with respect to the DT neutron generator.}
\label{fig:apisetup}
\end{figure}

The CFD parameters optimized in Section~\ref{sec:na22} were applied to the DT API configuration shown in Fig.~\ref{fig:apisetup}, in which a 3-mm-thick titanium sample was placed within the API cone, approximately 30~cm from the neutron beam spot. Titanium was chosen because there are no significant amounts of titanium in the room, which enables a high signal-to-noise ratio measurement with little to no background in the regions of interest of the $\gamma$-ray spectrum.

The LaBr\textsubscript{3} and HPGe $\gamma$-ray detectors described in Section~\ref{sec:na22setup} were used in this experiment. The $\alpha$-particle detector is based on a YAP(Ce) scintillator (Crytur) integrated into a custom-built $\alpha$-particle detector assembly with associated readout electronics \cite{ayllon_alpha}. Neutrons were produced by an Adelphi DT108 compact DT neutron generator. A complete characterization of the API system can be found in \cite{ayllon_rsi}.

\subsection{Time Resolution Measurements With API}
\label{sec:apiresults}

The optimized HPGe CFD parameters from Section~\ref{sec:cfdopt} ($D = 14$, $\omega = 0.28$) were applied offline to the HPGe waveforms recorded in the API configuration, in which timing coincidences occur between the $\gamma$-ray detector and the YAP(Ce) $\alpha$-particle detector. The LaBr\textsubscript{3} and YAP(Ce) timestamps were obtained with the PIXIE-16 onboard CFD. Two measurements were acquired: 2.5~h with the titanium sample and 2.0~h without it (background).

\begin{figure}[!t]
\centering
\includegraphics[width=\columnwidth]{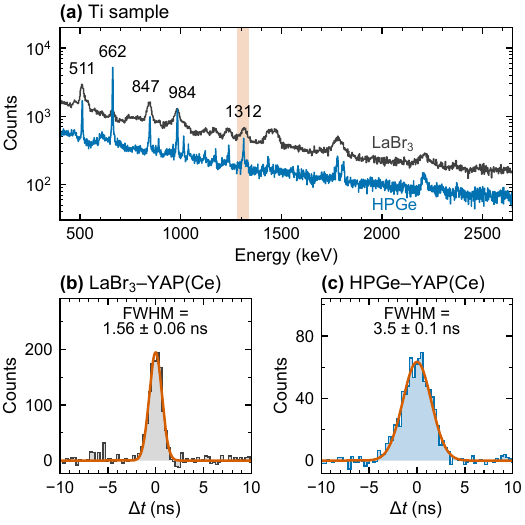}
\caption{(a) API $\gamma$-ray spectra of a thin titanium sample measured with HPGe and LaBr\textsubscript{3} (no TOF gate), and the corresponding $\alpha$--$\gamma$ time-difference spectra gated around the 1312-keV \textsuperscript{48}Ti inelastic $\gamma$-ray for (b) LaBr\textsubscript{3}--YAP(Ce) and (c) HPGe--YAP(Ce).}
\label{fig:titanium}
\end{figure}

The API $\gamma$-ray energy spectra of the titanium sample measured with the LaBr\textsubscript{3} and HPGe detectors are shown in Fig.~\ref{fig:titanium}(a). These spectra are not gated on TOF. The 662-keV line arises from random coincidences with a \textsuperscript{137}Cs source in the room. Figs.~\ref{fig:titanium}(b) and \ref{fig:titanium}(c) show the time-difference spectra of the LaBr\textsubscript{3}--YAP(Ce) and HPGe--YAP(Ce) pairs, gated in energy around the 1312-keV $\gamma$-ray from inelastic neutron scattering on \textsuperscript{48}Ti. The background under the $\gamma$-ray peak was removed by subtracting the average time spectrum of two energy side bands, and the quoted uncertainties are statistical. The API peaks were fitted with a single Gaussian over the full time range; at 984~keV, where the peak has a small tail, this slightly overestimates the FWHM. The HPGe--YAP(Ce) TOF distribution yields a FWHM of 3.5~$\pm$~0.1~ns at this energy, compared with 1.56~$\pm$~0.06~ns for LaBr\textsubscript{3}--YAP(Ce). Gating the same data on the 984-keV \textsuperscript{48}Ti line yields 4.5~$\pm$~0.1~ns for HPGe--YAP(Ce) and 1.73~$\pm$~0.04~ns for LaBr\textsubscript{3}--YAP(Ce). The scintillator values are larger than the approximately 1.25~ns inferred at 4.4~MeV in \cite{ayllon_rsi}, as expected from the smaller signals at lower $\gamma$-ray energies. All measured resolutions are summarized in Table~\ref{tab:resolution}. Although the \textsuperscript{22}Na and API measurements use different timing partners for the HPGe (LaBr\textsubscript{3} and YAP(Ce), respectively), both are fast scintillators whose contribution is small compared with that of the HPGe. The HPGe results can therefore be compared qualitatively as a function of energy. Repeating the grid search at 984 and 1312~keV improved the FWHM by less than 0.1~ns relative to the parameters optimized at 511~keV, which is within the statistical uncertainty, whereas values of $\omega$ below approximately 0.15 degraded the resolution even when $D$ was reoptimized. A single set of HPGe CFD parameters was therefore used at all energies.

The HPGe energy resolution was measured to be 0.37\% at 662~keV, confirming that both high spectroscopic performance and good timing are achievable. Note the significant energy resolution improvement between LaBr\textsubscript{3}-based API and HPGe in Fig.~\ref{fig:titanium}(a).

\begin{table}[!t]
\caption{Summary of Measured Timing Resolutions (FWHM)}
\label{tab:resolution}
\centering
\begin{tabular}{llcc}
\hline
Detector pair & Source & Energy (keV) & FWHM (ns)\\
\hline
LaBr\textsubscript{3}--CeBr\textsubscript{3} & \textsuperscript{22}Na & 511 & 1.10~$\pm$~0.03\\
LaBr\textsubscript{3}--HPGe & \textsuperscript{22}Na & 511 & 5.8~$\pm$~0.3\\
HPGe--YAP(Ce) & API, \textsuperscript{48}Ti & 984 & 4.5~$\pm$~0.1\\
HPGe--YAP(Ce) & API, \textsuperscript{48}Ti & 1312 & 3.5~$\pm$~0.1\\
LaBr\textsubscript{3}--YAP(Ce) & API, \textsuperscript{48}Ti & 984 & 1.73~$\pm$~0.04\\
LaBr\textsubscript{3}--YAP(Ce) & API, \textsuperscript{48}Ti & 1312 & 1.56~$\pm$~0.06\\
\hline
\end{tabular}
\end{table}

\begin{figure}[!t]
\centering
\includegraphics[width=\columnwidth]{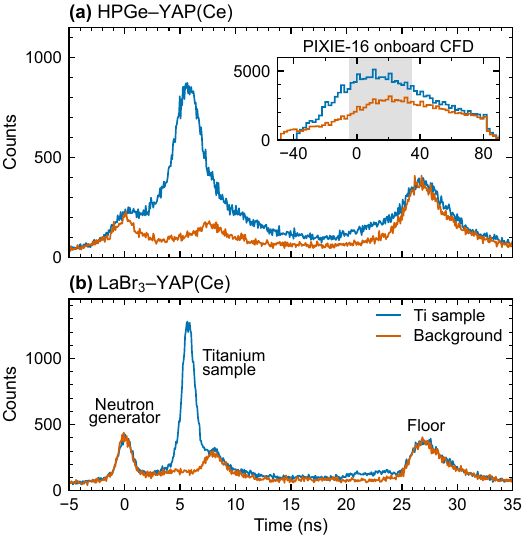}
\caption{Overall API time-difference spectrum of a titanium target, with and without the sample, for (a) HPGe--YAP(Ce) and (b) LaBr\textsubscript{3}--YAP(Ce). The inset in (a) shows the spectrum obtained with the PIXIE-16 onboard CFD before optimization; the shaded band marks the time range of the main panel. The background is normalized to the number of detected $\alpha$-particles.}
\label{fig:timespectrum}
\end{figure}

The full API time-difference spectrum, integrated over all $\gamma$-ray energies, is shown in Fig.~\ref{fig:timespectrum} for both detector pairs. This spectrum encodes the depth distribution of neutron interactions and is the primary quantity used for 3D image reconstruction. As expected, LaBr\textsubscript{3} achieves narrower TOF peaks than HPGe. However, the HPGe spectrum clearly separates the irradiated titanium sample from the floor, while the neutron generator, approximately 6~ns before the sample, appears only as a shoulder. This indicates that HPGe timing can provide coarse depth localization in some practical API geometries, although no image reconstruction was performed in this work. For comparison, the inset of Fig.~\ref{fig:timespectrum}(a) shows the same Ti events timed with the PIXIE-16 onboard CFD (fixed set of parameters), which cannot resolve the fast HPGe pulse onsets and gives no discernible time structure.

\section{Discussion}
\label{sec:discussion}

\subsection{Noise Reduction in the HPGe Detector Chain}
\label{sec:noise}

Achieving the 3.5~ns time resolution at 1312~keV reported here required careful attention to noise in the HPGe detector chain, because electronic noise is known to degrade both timing and energy resolution \cite{knoll}. HPGe detectors of this type are particularly susceptible to ground loops arising from the multiple independent ground paths present in a typical experimental setup: the signal cable grounds through the DAQ, the preamplifier power cable grounds through the Nuclear Instrumentation Module (NIM) crate, and the high-voltage (HV) cable grounds through the HV power supply. When these ground potentials differ, low-frequency and high-frequency noise currents circulate through the system and appear as baseline fluctuations on the digitized pulse, corrupting the CFD zero crossing and introducing false or displaced timestamps. Even when the ground potentials are equal, a ground loop can act as an antenna and pick up electromagnetic interference in proportion to its enclosed area, which can be reduced by minimizing the loop area, for example with twisted-pair cabling. These effects are particularly enhanced for low values of $\omega$ and/or low-energy $\gamma$-rays.

Several measures were implemented to mitigate this. The outer aluminum housing of the detector was electrically isolated, the shield braid of the safe high voltage (SHV) cable carrying the detector bias was cut to break the ground return path through the power supply, and ferrite chokes were added to every cable entering or exiting the HPGe assembly. Together, these interventions reduced the baseline noise and the spurious CFD zero crossings that would otherwise degrade the timing resolution. Lower noise is also expected to benefit the energy resolution. In the measurements of Section~\ref{sec:cfdopt}, the baseline noise of the digitized HPGe waveforms was approximately 0.8\% RMS of the 511-keV pulse amplitude, equivalent to approximately 4~keV, before smoothing. No dataset recorded before these changes is available, so their contribution is not quantified here. We emphasize that these grounding considerations are not specific to this experimental configuration, but rather they are broadly applicable to many HPGe-based coincidence timing systems.

\subsection{Radiation Tolerance and Choice of HPGe Detector Type}
\label{sec:radiation}

A practical concern in high-neutron-flux environments such as API is radiation damage to the HPGe crystal. Exposure to high-energy neutrons displaces lattice atoms, creating defect sites that act as charge trapping centers. This manifests as low-energy tailing on $\gamma$-ray peaks and a progressive degradation of energy resolution, which is precisely the quantity that motivates the use of HPGe over scintillators in the first place. We observed this effect during operation and found that its onset is rapid if the detector is not adequately shielded from direct neutron flux.

Several strategies can mitigate radiation damage. Keeping the detector at cryogenic temperature during and after neutron exposure limits the migration and clustering of the induced defects, and the accumulated damage can be largely reversed by thermal annealing at elevated temperature \cite{kraner,peplowski_anneal}. Shielding the HPGe from direct neutron exposure where geometrically feasible also reduces the damage rate. Critically, the choice of detector type plays an important role: n-type HPGe detectors are significantly more radiation resistant than p-type detectors, because the dominant charge-trapping defects introduced by fast neutron damage primarily affect hole collection, and in n-type detectors it is electrons (not holes) that are collected across the longer drift path \cite{kraner,peplowski_anneal}. For API applications involving prolonged exposure to 14-MeV neutrons, n-type HPGe detectors are therefore the preferred choice and were used in this work.

\section{Conclusions and Outlook}
\label{sec:conclusions}

We have demonstrated that a few-nanosecond TOF resolution is achievable in a DT API system coupled to an HPGe $\gamma$-ray detector, corresponding to an estimated depth resolution of approximately 18~cm at 1312~keV alongside an energy resolution of 0.37\% at 662~keV. This was accomplished through digital CFD-based timing with systematic offline optimization of the CFD parameters, supported by careful noise control in the HPGe detector chain. Since the timing analysis is performed offline, it can always be retroactively improved in the future without rerunning the experiment.

At 1312~keV, the HPGe--YAP(Ce) resolution is about twice that of LaBr\textsubscript{3}--YAP(Ce), which was timed with the onboard CFD. The remaining gap is set by electronic noise and pulse shape variation. The combination of HPGe energy resolution with tagged neutron interrogation therefore opens access to a range of applications where traditional scintillator-based API has been fundamentally limited. The improved elemental sensitivity enables detection of trace elements and isotopically distinct signatures that would be unresolvable with scintillator-based systems, while the higher spectral purity reduces systematic uncertainties in $\gamma$-ray peak identification and quantification. Specific applications that stand to benefit include high-precision prompt $\gamma$-ray production cross-section measurements, elemental and isotopic imaging for national security and contraband detection, on-site mineral assay for mining and critical materials, and planetary science missions requiring in-situ compositional analysis. In all of these contexts, the approximately eightfold improvement in energy resolution over LaBr\textsubscript{3} or CeBr\textsubscript{3} translates directly into improved signal-to-noise, reduced peak interference, and access to isotope-specific $\gamma$-ray signatures.

Several developments are underway to further advance the system. On the preamplifier side, the current resistive feedback preamplifier can be replaced with a transistor reset preamplifier (TRP) circuit. Unlike resistive feedback designs, in which the feedback resistor contributes noise and the output is subject to pile-up and saturation at high count rates, the TRP periodically resets the integration stage, allowing the system to handle significantly higher neutron fluxes without sacrificing energy or timing resolution, which is an important consideration for future high-rate API measurements.

On the data acquisition side, we are currently developing a dedicated real-time processing pipeline on an FPGA, the AMD Zynq UltraScale+ radio-frequency system-on-chip (RFSoC) ZCU208, that will perform CFD timing and energy extraction onboard, eliminating the need to record and store full HPGe waveforms. This represents a significant step toward a deployable, self-contained API system capable of operating in field conditions where storage bandwidth and offline processing time are constrained \cite{ayllon_npj}.

Finally, the system presented here was originally developed for precision measurements of prompt $\gamma$-ray production cross sections as part of the Berkeley Atlas project at Lawrence Berkeley National Laboratory. These measurements will provide high-quality nuclear data for a broad range of applications, from radiation transport simulations to elemental analysis algorithms in applied neutron interrogation systems.

\section*{Data}
Data used in this paper and the analysis scripts are available on Zenodo \cite{zenodo}.

\section*{Acknowledgment}
The authors thank Takeshi Katayanagi for mechanical support. The authors used Claude (Anthropic) \cite{claude} for editing the text, checking grammar, and preparing some analysis scripts, mostly for plotting styles. The authors reviewed all content and take full responsibility for it.

\end{document}